\documentclass[a4paper, 10pt, twocolumn]{article} 
\usepackage[british]{babel}
\usepackage{microtype}
\usepackage{amsmath,amsfonts,amsthm}
\usepackage[svgnames,table]{xcolor}
\definecolor{GammaDarkGreen}{rgb}{0.113,0.278,0.2745}
\definecolor{GammaCharcoal}{rgb}{0.0706, 0.0706, 0.0706}
\definecolor{GammaRed}{HTML}{B71325}
\definecolor{GammaGreen}{HTML}{004846}
\usepackage{booktabs}
\usepackage{lastpage}
\usepackage{graphicx}
\usepackage{enumitem}
\setlist{leftmargin=*,itemsep=0.4ex,parsep=0ex,topsep=0.8ex,partopsep=0ex}
\setlist[itemize]{label=\color{GammaRed}$\triangleright$}
\usepackage{sectsty}
\chapterfont{\normalfont\Large\color{GammaRed}}
\sectionfont{\normalfont\Large\color{GammaRed}}
\subsectionfont{\normalfont\large\color{GammaCharcoal}}
\subsubsectionfont{\normalfont\normalsize\color{GammaGreen}}

\usepackage{subfig}

\usepackage{caption}
\DeclareCaptionLabelFormat{abbrevfig}{\color{GammaRed}Fig.\ #2}
\DeclareCaptionLabelFormat{abbrevtab}{\color{GammaRed}Tab.\ #2}
\usepackage[pdftex]{hyperref}
\pdftrailerid{}
\hypersetup{colorlinks=true,linkcolor=GammaDarkGreen,citecolor=GammaDarkGreen,filecolor=GammaDarkGreen,urlcolor=GammaDarkGreen}

\addto\extrasenglish{%
}

\usepackage{geometry}
\usepackage[utf8]{inputenc}
\usepackage[T1]{fontenc}
\IfFileExists{nimbusmononarrow.sty}{\usepackage{nimbusmononarrow}}{}
\usepackage{tgheros}
\usepackage{sansmath}
\usepackage{fancyhdr}
\usepackage{titling}

\newcommand{\authorstyle}[1]{{\large\color{GammaCharcoal}#1}}
\newcommand{\institution}[1]{{\footnotesize\itshape\color{GammaDarkGreen}#1\/}}
\newcommand{\onbehalf}[1]{{\large\color{GammaCharcoal}#1}}

\pretitle{%
    \noindent
    \begin{minipage}[t]{0.63\textwidth}\vspace{20pt}
        \LARGE\color{GammaRed}
}

\posttitle{%
    \end{minipage}%
    \hfill
    \begin{minipage}[t]{0.33\textwidth}\vspace{-50pt}
        \raggedleft
        \includegraphics[width=\linewidth]{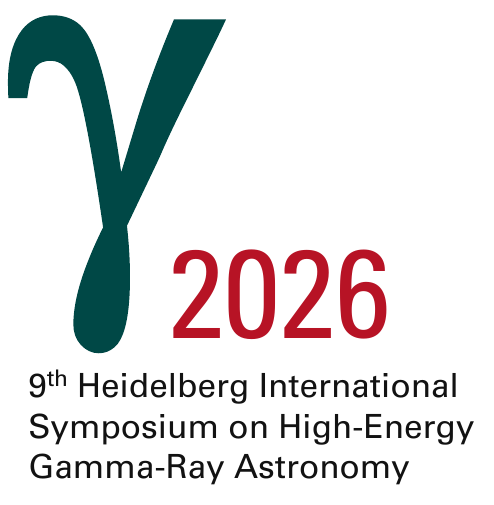}
    \end{minipage}%
}

\preauthor{\color{GammaDarkGreen}}
\postauthor{}
\predate{\begin{flushleft}\large\color{GammaRed}}
\postdate{\par\end{flushleft}}

\usepackage{lettrine}
\usepackage{xstring}
\newcommand{\initial}[1]{\lettrine[lines=2,findent=4pt,nindent=0pt]{\color{GammaRed}\emph{#1}}{}}
\newcommand{\lettrineabstract}[1]{\StrLeft{#1}{1}[\firstletter]\initial{\firstletter}\emph{{\StrGobbleLeft{#1}{1}}}}

\usepackage[backend=bibtex,style=numeric-comp,sorting=none,giveninits=true,citestyle=numeric]{biblatex}
\usepackage[autostyle=true]{csquotes}

\title{ Impact of interstellar emission model on Fermi-LAT unassociated sources }

\author{
	\authorstyle{J.~Ballet\textcolor{GammaDarkGreen}{\textsuperscript{1}}, J.-M.~Casandjian\textcolor{GammaDarkGreen}{\textsuperscript{1}} and M.~Kerr\textcolor{GammaDarkGreen}{\textsuperscript{2}} \onbehalf{for the Fermi-LAT Collaboration}}
	\newline\newline
    {\footnotesize
        \textsuperscript{\color{GammaDarkGreen}1}\institution{Universit\'e Paris Saclay and Universit\'e Paris Cit\'e, CEA, CNRS, AIM, F-91191 Gif-sur-Yvette, France}
    }\\
    {\footnotesize
        \textsuperscript{\color{GammaDarkGreen}2}\institution{Space Science Division, Naval Research Laboratory, Washington, DC 20375-5352, USA}
    }\\
}

\date{\today}
\newcommand{\website}{\href{https://plan.events.mpg.de/event/543/}{Proceedings of the 9th Heidelberg Gamma-Ray Symposium}} 

\begin{document}
\sansmath\maketitle
\thispagestyle{fancy}

\lettrineabstract{
Abstract:\\
The unassociated population represents about 30\% of the sources in the 16-year Fermi-LAT catalog release (FL16Y), with nearly one half lying at low Galactic latitudes.
Those Galactic unassociated (GU) sources have distinct spectral and spatial characteristics, but their origin remains unclear.\\
The LAT interstellar emission model (IEM) accompanying the 4FGL catalog (and also used for the FL16Y catalog) was developed with 8 years of survey data and represents a major source of systematic uncertainty. The Fermi-LAT collaboration is striving to construct a new IEM for the next 5FGL catalog. Several approaches, based on advanced methods, use the LAT data themselves to modulate the gas templates and add uncharted components.\\
Early tests have shown that GUs are particularly sensitive to the underlying IEM. This report focuses on the impact those improving IEMs have on the GUs, trying to quantify what fraction of the GUs could be missing interstellar emission (either missing gas or Inverse Compton emission).
}

\section{Introduction}
Because of the limited and energy-dependent angular resolution of the Fermi-LAT ($\simeq 5^{\rm o}$ at 0.1 GeV, $\simeq 0.8^{\rm o}$ at 1 GeV, down to $\simeq 0.1^{\rm o}$ above 10 GeV), analyzing point sources requires a model of the underlying diffuse emission of interstellar origin.
The interstellar emission model (IEM) used for the Fermi-LAT 4FGL catalogs and later ones (iem\_v07\footnote{See \url{https://fermi.gsfc.nasa.gov/ssc/data/analysis/software/aux/4fgl/Galactic_Diffuse_Emission_Model_for_the_4FGL_Catalog_Analysis.pdf}}) was based on CO and HI rings at good angular resolution of at most 0.25$^{\rm o}$. Another template was added for the dark neutral medium, obtained from the dust excess in Planck maps vs CO and HI maps.
An important feature of that model was the data-based patch meant to include in the diffuse model $\gamma$-ray features not seen in gas maps, such as the Fermi bubbles, Loop I and additional emission along the Galactic plane, smoothing out structures below 2$^{\rm o}$ scale.

The precision of that model was quantified to approximately 3\%, from residuals observed directly in sky maps or spectra.
The variations of the diffuse normalization fit in regions of the sky are at the same level.
That level of residuals is good, but larger than the statistical precision of the LAT data after 16 years.
To cope with that the LAT catalog team introduced logLikelihood weights \cite{LAT20_4FGL} that cap the statistical precision at energies and places in the sky where it would get below 3\% (mostly below 1 GeV and in the Galactic ridge). This limits spurious sources and reports reasonable errors but also reduces sensitivity.
Reducing the residuals from 3\% to 2\% would increase the weights by a factor 2 below 1 GeV in the Galactic plane, recovering part of the statistical power of the LAT data.

The 4FGL-DR4 catalog \cite{LAT24_4FGLDR4} contains more than 1000 unassociated sources at low latitudes (GUs), more than half of all LAT sources at $|b|<10^{\rm o}$ \cite{LAT26_GUs}.
GUs are sharply peaked at the Galactic plane, with a broad shoulder, unlike the pulsars (dominant source population). They are also clustered.
The photons attributed to GUs have a similar spatial distribution to those coming from CO clouds. The GUs to CO ratio is a factor 0.14, so altering the gas emission by a few \% can impact them.
GUs have soft curved spectra. In the curvature vs peak energy (in $\nu F_\nu$) plane, they occupy a specific locus, somewhat different from pulsars and quite distinct from blazars.
That spectral distribution can be reproduced by moderately extended sources ($\sigma \simeq 0.2^{\rm o}$) with the same spectrum as interstellar emission (possibly gas clumps unobserved at other wavelengths).
Star-forming regions could be nearly half of all GUs in the plane, but not in the shoulder.

\section{Improving the interstellar emission model}

Our general goal is to improve the foreground model over which we detect $\gamma$-ray point sources, thereby reducing spatial and spectral residuals. As before, we start with known templates of diffuse emission, which provide the spatial structure at scales that could be confused with point sources at the angular resolution of the LAT. Contrary to previous efforts, we do not decompose the gas into Galactic rings and use only one dust map. 
In addition, since we know that part of the $\gamma$-ray diffuse emission does not have any direct multi-wavelength counterpart that could be used as a template, we integrate data-based features. We do not discuss here the nature of those diffuse features.
The point and extended sources in the 4FGL-DR4 catalog are entered explicitly and fit individually during the optimization.
The fits also include an isotropic component (representing the unresolved source background and intrumental background) with a free spectrum, and fixed 3D templates for the Sun (disk and inverse Compton) and Moon.
The collaboration is working on two different methods, outlined below.

\subsection{Direct likelihood}
\label{JMC}

\begin{figure}
    \centering
    \includegraphics[width=\linewidth]{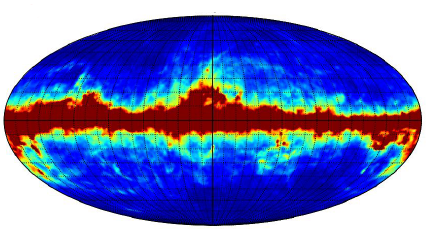}
    \includegraphics[width=\linewidth]{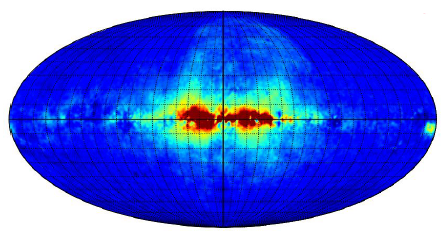}
    \includegraphics[width=\linewidth]{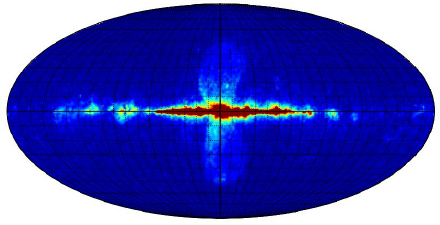}
    \caption{Preliminary maps of the components that go into the direct likelihood model, distinguished by their spectra. The color scales are linear, chosen to emphasize the faint structures outside the Galactic plane. Top: $\pi_0$-like spectrum; center: inverse Compton-like spectrum; bottom: hard spectrum}
    \label{fig:JMC0226}
\end{figure}

This approach fits the LAT data directly by maximum likelihood over 35 energy bins from 30 MeV to 200 GeV. The spatial bins are defined in HEALPix \cite{Gor05_HEALPix}.
In detail, the event selection\footnote{See \url{https://fermi.gsfc.nasa.gov/ssc/data/access/lat/lat_data_products.html}} is P8R3\_SOURCE with:
\begin{itemize}[label=\color{GammaRed}\Large\textbullet]
    \item PSF2 and PSF3 with zenith angle $< 80^{\rm o}$ at N$_{\textrm{side}} = 128$ (0.5$^{\rm o}$ pixels) up to 370 MeV
    \item all event types at N$_{\textrm{side}} = 256$ (0.25$^{\rm o}$ pixels) with zenith angle $< 90^{\rm o}$ up to 2.8 GeV
    \item all event types at N$_{\textrm{side}} = 256$ with zenith angle $< 100^{\rm o}$ above 2.8 GeV
\end{itemize}
We add a component for the Earth limb, with a free spectrum and a spatial template obtained by comparing data maps with maximum zenith angles set to 80$^{\rm o}$ (as in our selection) and 60$^{\rm o}$ (no limb at all).
DR4 sources flagged as Soft Galactic Unassociated sources (SGUs \cite{LAT22_4FGLDR3}) and at $|b|>1^{\rm o}$ (in the shoulder) are not considered in the fit (because they could be missing diffuse emission).

Each component is represented by a spatial map times a spectrum (so the spectrum of a given component is free, but assumed to be the same everywhere). The fit proceeds iteratively, and each iteration consists in two steps:
\begin{itemize}[label=\color{GammaRed}\Large\textbullet]
    \item Adjusting the spectrum (intensity in each bin) of each component for the current spatial templates
    \item Adjusting the spatial distribution of each component at low-resolution (N$_{\textrm{side}} = 64$ TBC) for the current spectra
\end{itemize}

Three components were defined from their spectra, illustrated in Fig. \ref{fig:JMC0226} (from top to bottom):
\begin{itemize}[label=\color{GammaRed}\Large\textbullet]
    \item $\pi_0$ (major component); the starting point is the Planck map of dust optical depth \cite{JMC22_dust} modulated as a function of gas column density to attenuate very strong optical depths
    \item Inverse Compton; the starting point is a spatial template predicted from the cosmic-ray electron model of \cite{Orlando2018} and it evolves to include other soft features such as Loop I \cite{LAT09_LoopI} and general Galactic emission
    \item Hard; this component is entirely data-based, and captures all hard features such as the Fermi bubbles \cite{LAT14_bubbles} and hard emission in the Galactic plane
\end{itemize}
The process converges with those three spectral components.

\subsection{Information Field Theory (IFT)}
\label{MK}

\begin{figure}
    \centering
    \includegraphics[width=\linewidth]{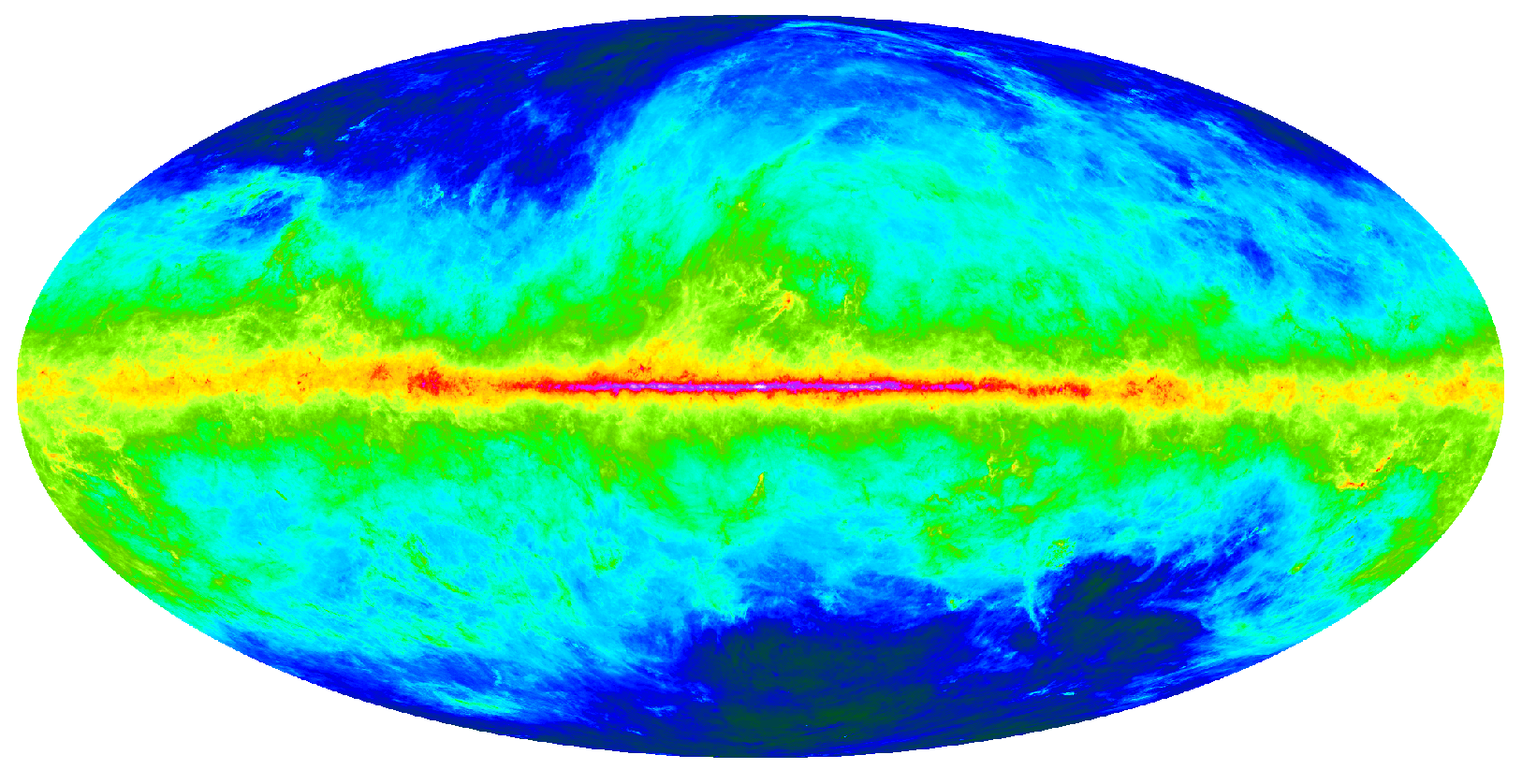}
    \includegraphics[width=\linewidth]{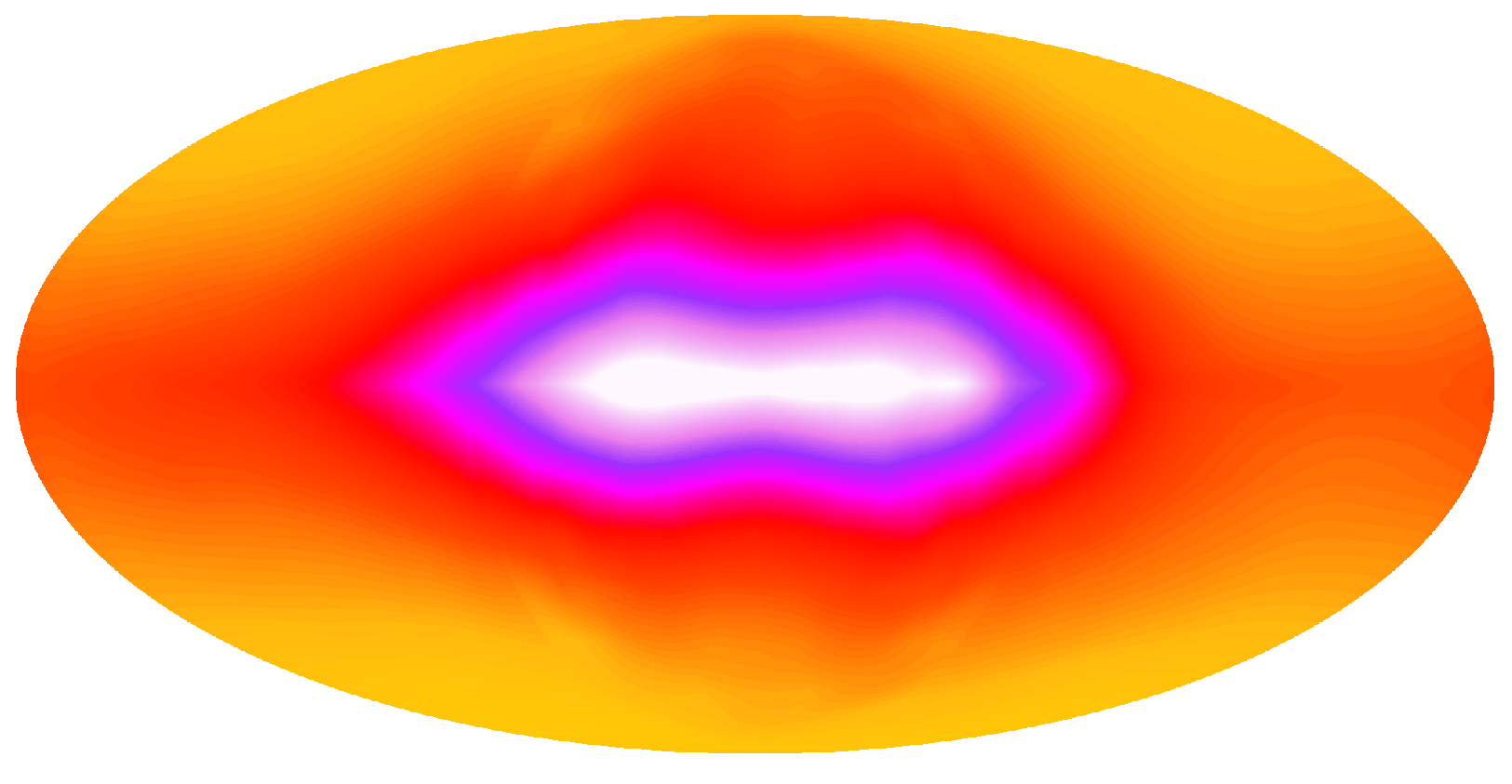}
    \includegraphics[width=\linewidth]{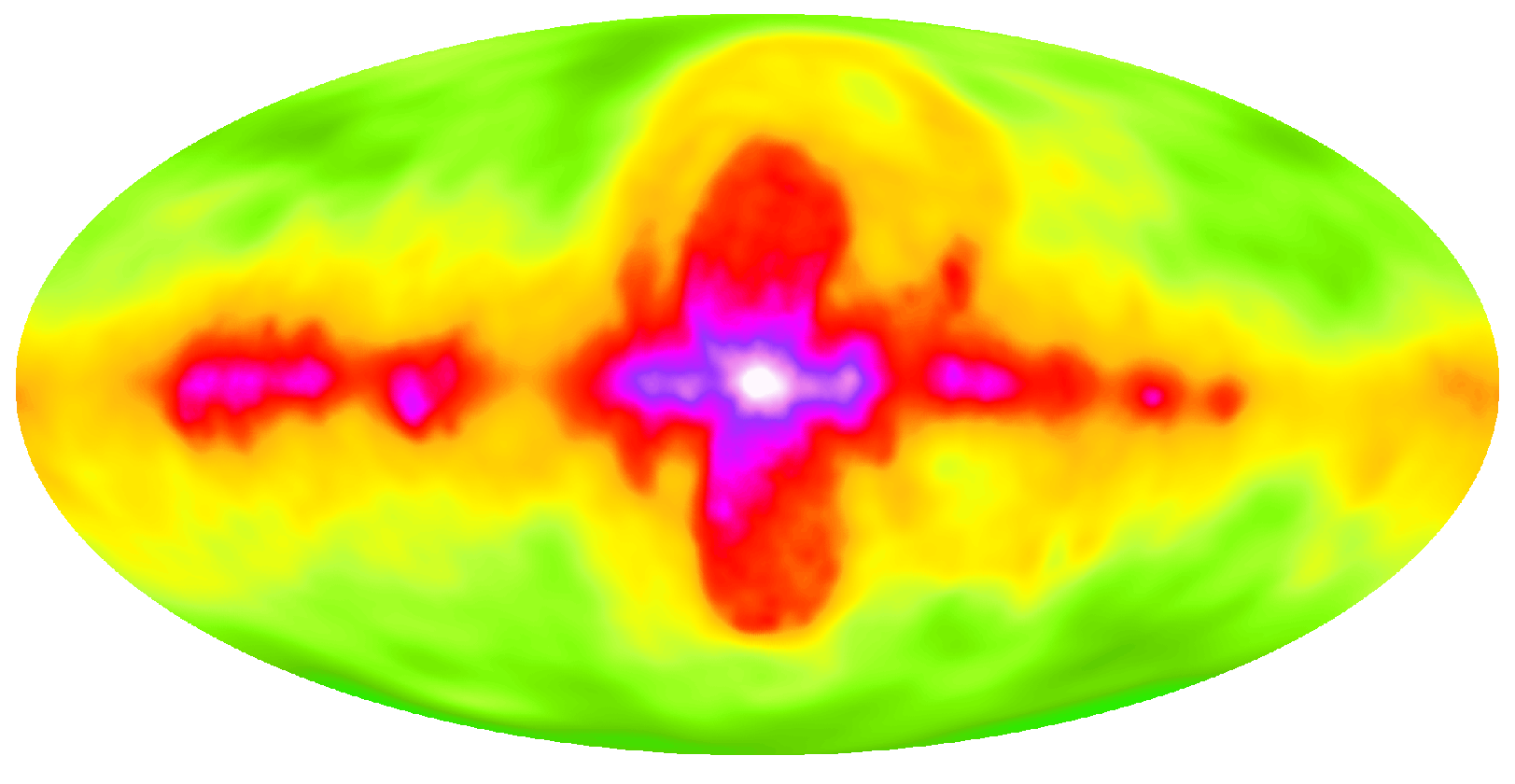}
    \includegraphics[width=\linewidth]{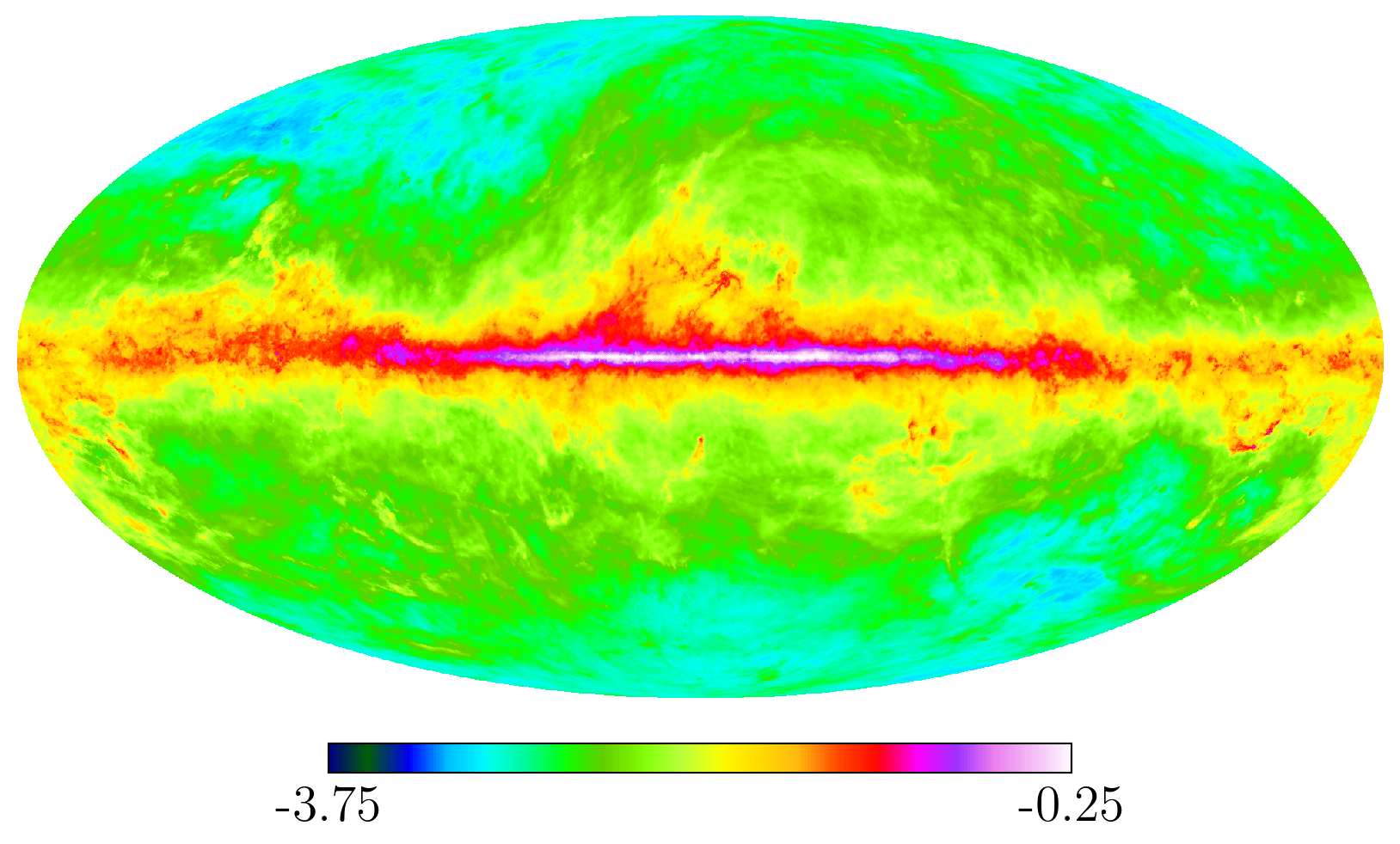}
    \caption{Preliminary maps at 2 GeV of the components that go into the IFT model. All maps share the same color scale in relative log$_{10}$ with respect to the maximum of the map (at 0). Top: $\pi_0$; second: inverse Compton; third: hard; bottom: Bremsstrahlung.}
    \label{fig:MK0526}
\end{figure}

This approach fits the LAT data over 13 broader energy bins from 56 MeV to 100 GeV, using the same graded data selection over zenith angle and event type as in 4FGL \cite{LAT20_4FGL}, and the same N$_{\textrm{side}} = 256$ HEALPixels as the direct likelihood approach (Sect. \ref{JMC}). It does not need a component for the Earth limb.
It uses the NIFTy (v8) package \cite{NIFTY23} in which each parameter is modulated spatially by fields whose power density spectra (PDS) follow decreasing power laws (to avoid putting too much power at small scales).

Four 3D components (not necessarily the same spectrum everywhere) were entered, illustrated in Fig. \ref{fig:MK0526}:
\begin{itemize}[label=\color{GammaRed}\Large\textbullet]
    \item $\pi_0$ (major component, two thirds of the total, with PDS as $k^{-2}$) based on the Planck dust map at 353 GHz of \cite{Planck48} and GALPROP \cite{PJM17_galprop} for the cosmic-ray spectrum
    \item Inverse Compton from GALPROP (PDS as $k^{-3}$)
    \item Flat spatial template (PDS as $k^{-3}$) but a hard spectral prior (broadly curved, peaking at 100 GeV in $\nu F_\nu$), accounting for the Fermi bubbles and hard emission in the Galactic plane
    \item Bremsstrahlung from GALPROP (PDS as $k^{-2}$)
\end{itemize}
Each component is modulated by a LogParabola spectral shape (three parameters depending on position: normalization, spectral index and curvature), so there are $4 \times 3 = 12$ fields in all, and the spectral modulation can differ from place to place.

\section{Impact on FL16Y sources}

We have then proceeded to test the impact of those preliminary IEMs on the catalog.
This test used exactly the same pipeline as the FL16Y catalog \cite{LAT26_FL16Y}, changing the IEM and the isotropic spectrum. The IEM is modulated by a power law and the isotropic norm is free in each region of interest, as in 4FGL-DR3 \cite{LAT22_4FGLDR3} (this differs slightly from what was done in 4FGL-DR4 \cite{LAT24_4FGLDR4} and FL16Y, in which the isotropic was fixed).
No source-finding step was included in the comparison, but the full set of FL16Y source seeds (obtained with an underlying diffuse model derived from iem\_v07, but different, as explained in Sect. 3.1.1 of  \cite{LAT20_4FGL}) was input in all cases, so the pipeline was free to prefer different sources in the end.

\subsection{Galactic sources vs interstellar model}
\label{sources}

This section focuses on the IFT model (Sect. \ref{MK}) for illustration, but the results are qualitatively similar with the direct likelihood model.

\begin{figure}
    \centering
    \includegraphics[width=\linewidth]{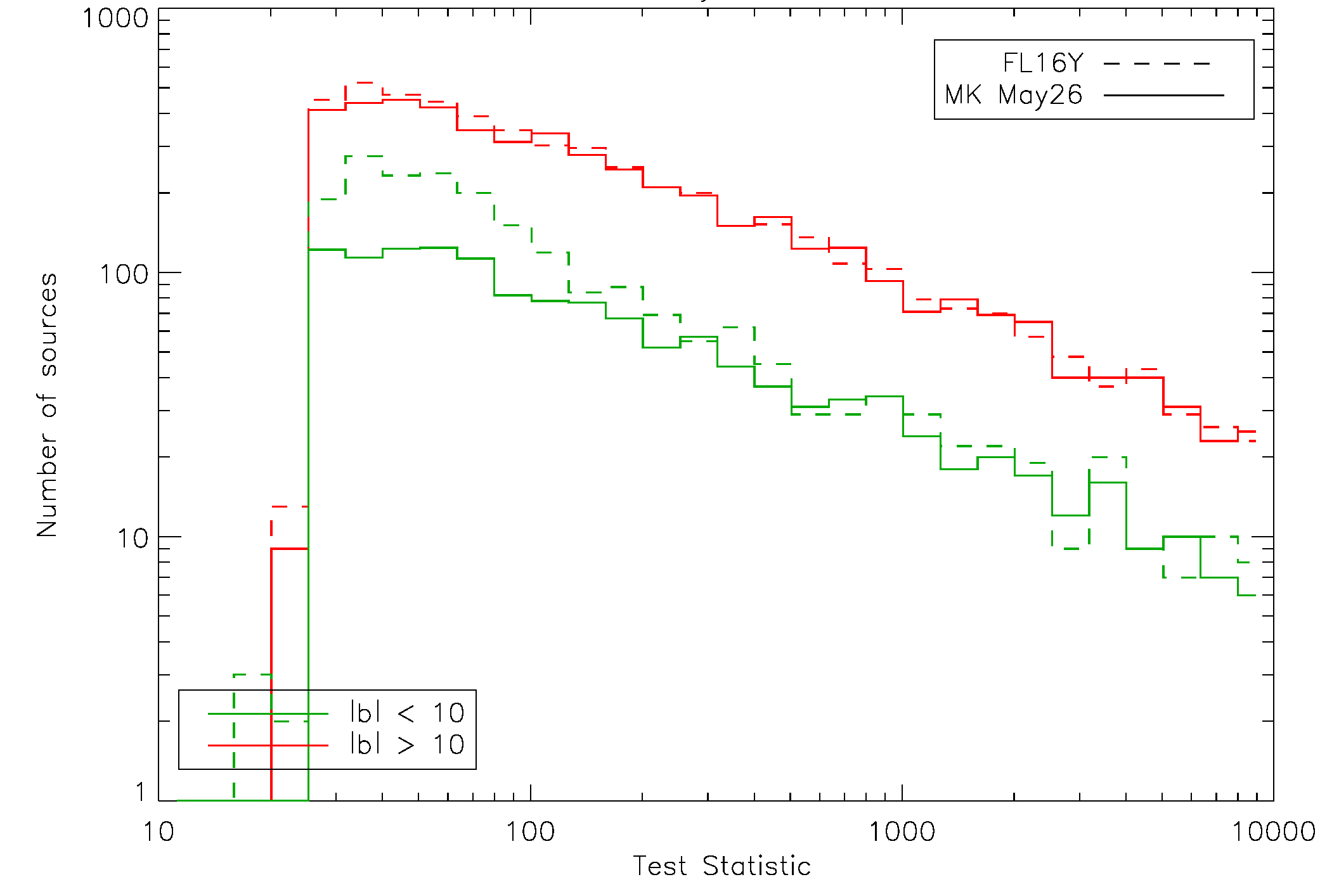}
    \caption{Preliminary histograms comparing the distribution of TS (log bins) in FL16Y (dashed) and with the IFT model (MK May26, solid). The Galactic plane ($|b|<10^{\rm o}$, green, below) is plotted separately from the rest of the sky (red, above).}
    \label{fig:TShist}
\end{figure}

The most striking difference is that the pipeline with the IFT model finds $\simeq$ 950 fewer sources than FL16Y ($- 13$\%), not counting transient sources at TS $< 25$ in FL16Y. Figure \ref{fig:TShist} shows that the difference is mainly in the Galactic plane and at test statistic TS $< 100$ (low significance $< 10 \sigma$).
At TS $> 100$, the pipeline with the IFT model finds $\simeq$ 100 fewer sources than FL16Y ($- 3$\%), so the effect decreases with TS but not very fast.
80\% of the lost sources are unassociated (or classified as SPP or UNK, meaning very uncertain).
Among the 85\% of FL16Y sources that are also considered significant with the IFT model, TS decreases by only 1\% outside the Galactic plane, but by 17\% (or $1 \sigma$) at $|b|<10^{\rm o}$. Shifting the FL16Y histogram (dashed green in Fig. \ref{fig:TShist}) by that amount, however, would not lose so many sources, indicating that the TS decrease is larger in the lost sources.

\begin{figure}
    \centering
    \includegraphics[width=\linewidth]{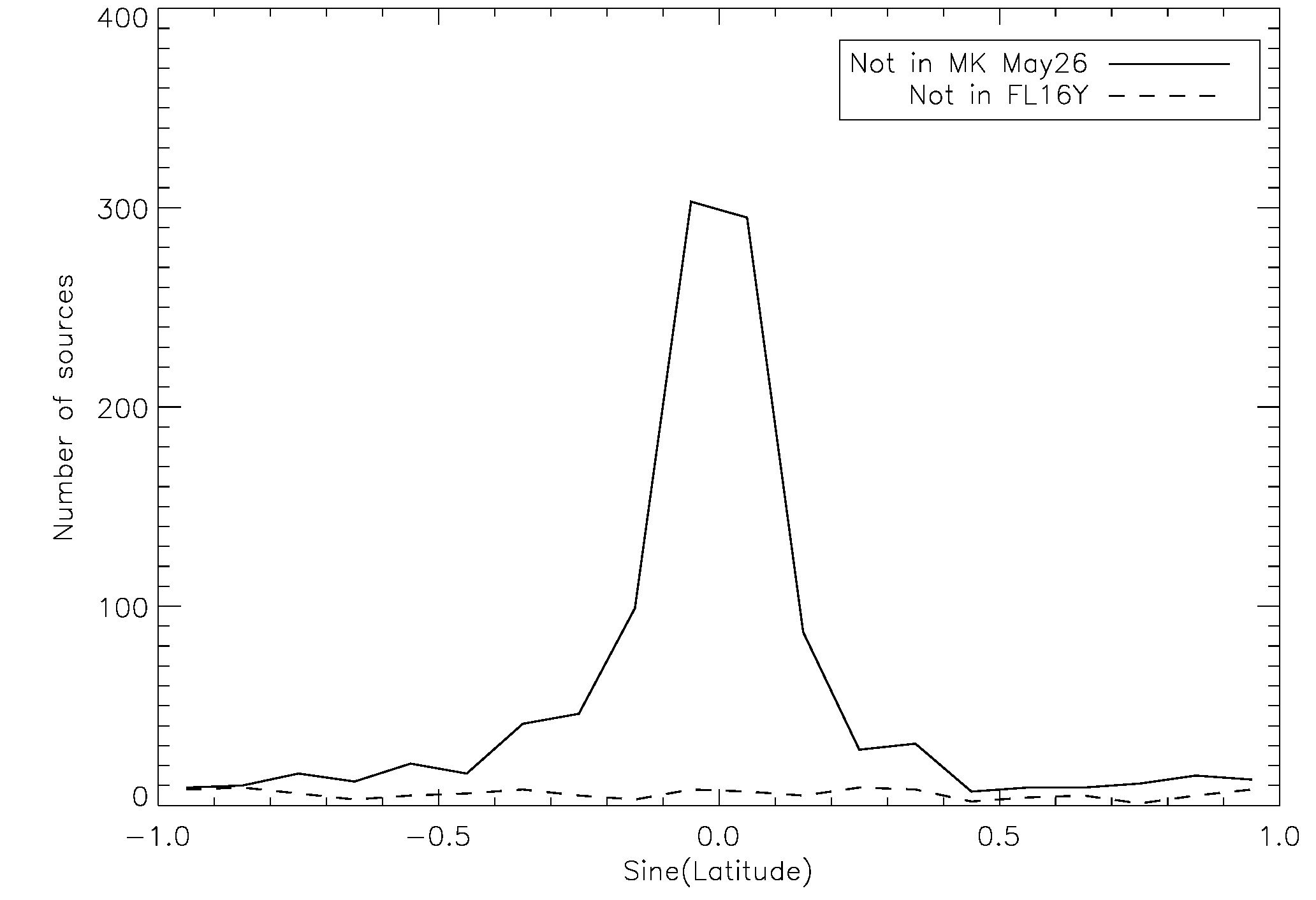}
    \caption{Preliminary latitude distributions of the sources found in FL16Y but not with the IFT model (not in MK May26, solid) and the reverse (not in FL16Y, dashed).}
    \label{fig:Lathist}
\end{figure}

Figure \ref{fig:Lathist} shows explicitly the Galactic latitude distribution of the sources that differ between FL16Y and the test with the IFT model. Those found with the IFT model but not in FL16Y are few and appear random (flat in $\sin b$). Those in FL16Y and not with the IFT model are much more numerous and concentrated within 15$^{\rm o}$ of the Galactic plane ($|\sin b| < 0.25$).

\begin{figure}
    \centering
    \includegraphics[width=\linewidth]{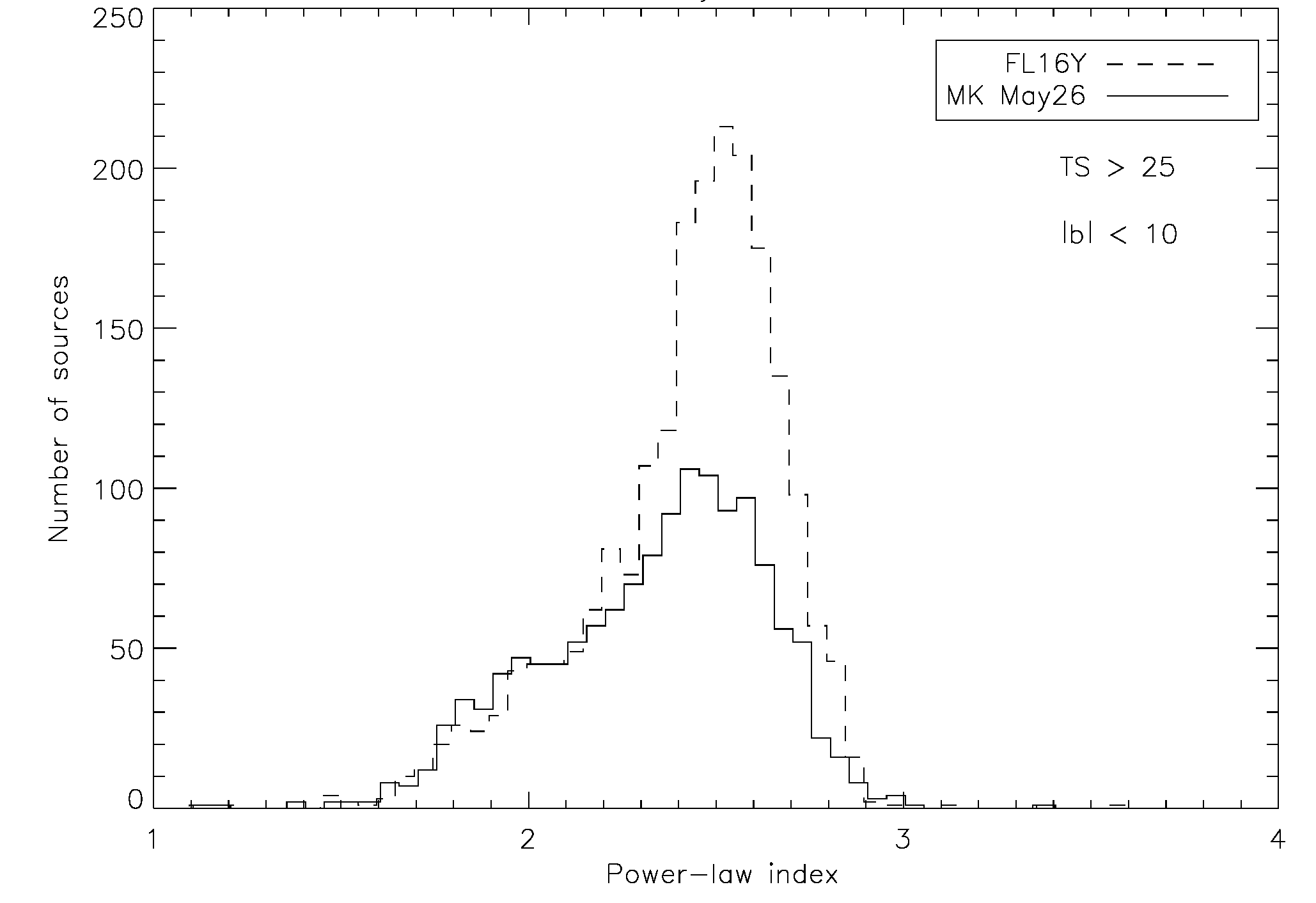}
    \caption{Preliminary distributions of the power-law indices of sources close to the Galactic plane ($|b|<10^{\rm o}$) in FL16Y (dashed) and with the IFT model (solid).}
    \label{fig:Gamhist}
\end{figure}

Figure \ref{fig:Gamhist}, concentrating on sources within 10$^{\rm o}$ of the Galactic plane, shows another strong difference. 
The sources lost from FL16Y are soft ($\Gamma > 2.4$).
Soft, unassociated and close to the Galactic plane are precisely the characteristics of the SGUs singled out in 4FGL-DR3 \cite{LAT22_4FGLDR3}. This shows that SGUs are particularly sensitive to the underlying IEM, and that a large fraction of them actually look collectively like diffuse emission.

Finally, despite including many fewer sources, the fit quality (logLikelhood) is better with the IFT model nearly everywhere.

\subsection{Residuals in Fourier space}
\label{FFT}

This section compares the residuals in Fourier space, as a function of scale, for FL16Y and the two tested models described in Sects. \ref{JMC} and \ref{MK}.
To simplify the approach, since the interstellar emission is concentrated around the Galactic plane, we ignore the spherical nature of the sky here and apply the Fourier transform in cartesian Galactic coordinates restricted to $|b| < 30^{\rm o}$, considering that the two sides are relatively symmetrical so they wrap around reasonably well in Fourier space.
We select Front events (about half the total, with better angular resolution than Back events) between 0.1 and 10 GeV, and use 0.1$^{\rm o}$ pixels, so that the pixel size has no effect in the range of wavenumbers that we show.
We subtract the full model (IEM, isotropic and sources fit with it) from the data.
After computing the raw PDS, we subtract the known flat Poisson noise level and normalize to the (noise-subtracted) PDS of the total signal, to end with relative residuals.

\begin{figure}
    \centering
    \includegraphics[width=\linewidth]{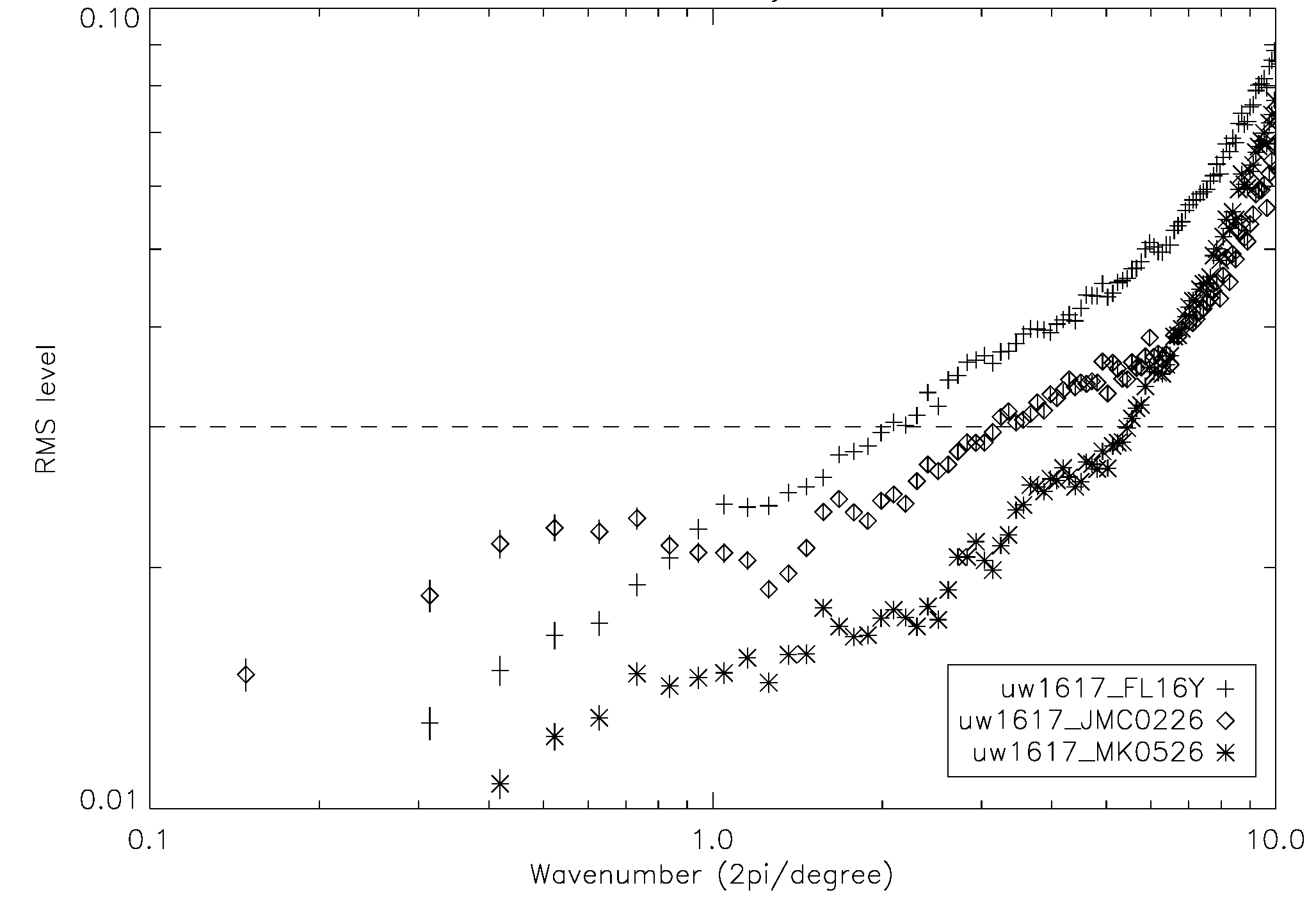}
    \caption{Preliminary power density spectra of the relative residuals for Front events integrated between 0.1 and 10 GeV at latitudes $|b| < 30^{\rm o}$. The three sets correspond to FL16Y (+ signs), the direct likelihood model (JMC0226 from Sect. \ref{JMC}, diamonds) and the IFT model (MK0526 from Sect. \ref{MK}, asterisks). A wavenumber of 1 corresponds to a 6.28$^{\rm o}$ scale, 10 to 0.63$^{\rm o}$. The dashed horizontal line is the current estimate of the level of residuals.}
    \label{fig:FFTAll}
\end{figure}

Figure \ref{fig:FFTAll} shows the results. The total PDS is dominated by sources at scales $< 2^{\rm o}$ or so (wavenumber $> 3$), so the steep rise toward the right of the plot (scales $< 1^{\rm o}$) is not due to limitations of the diffuse models.
The plot shows that the candidate IEMs do improve the residuals by a sizable amount. This was expected because they include more data-based parts than the previous model, but it is quantified here.
At $3^{\rm o}$ scale (wavenumber = 2), the iem\_v07 + FL16Y combination is around 3\%, the direct likelihood model nearly at 2\%, and the IFT model below 2\%.

\begin{figure}
    \centering
    \includegraphics[width=\linewidth]{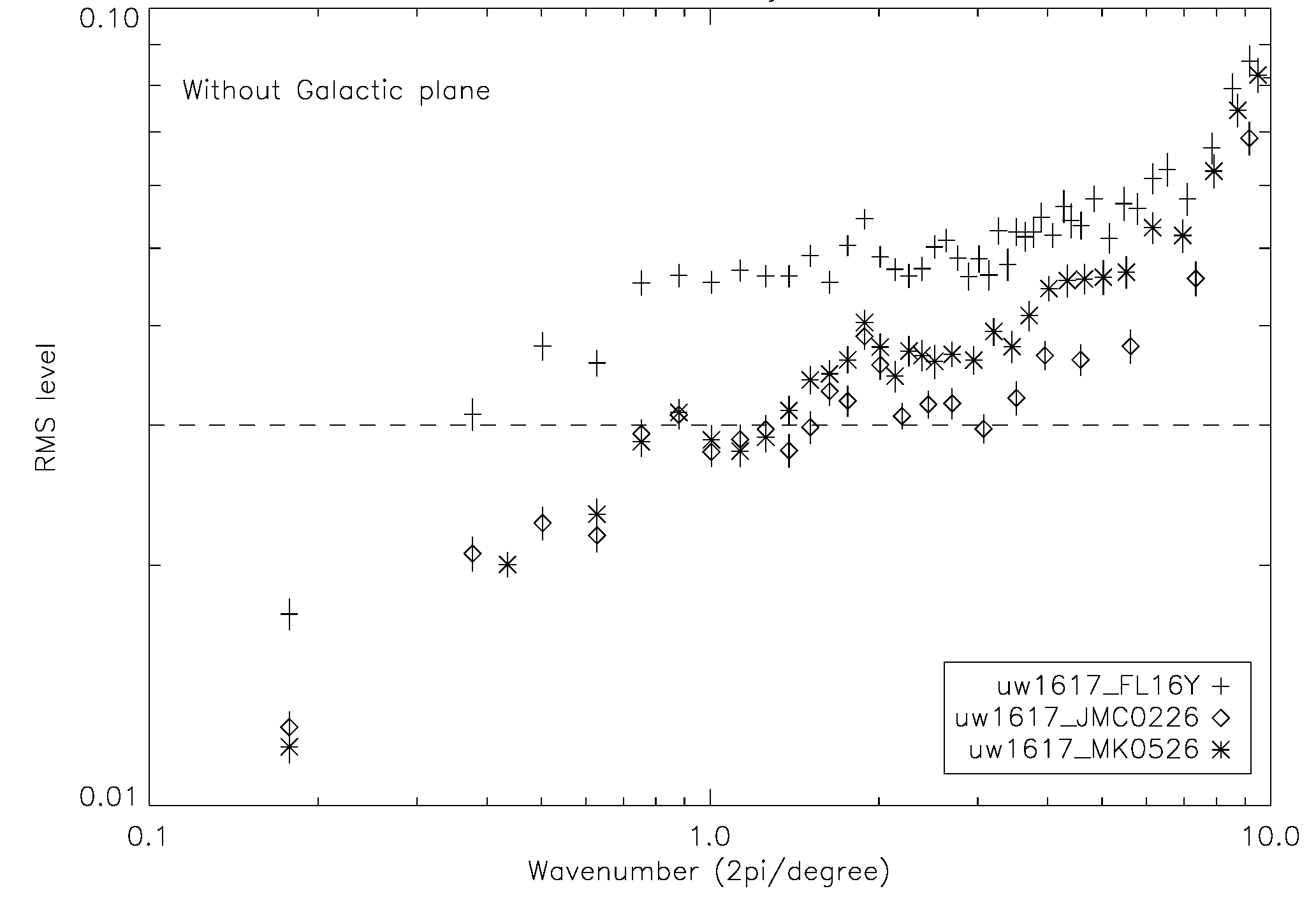}
    \caption{Same as Fig. \ref{fig:FFTAll}, but excising the Galactic plane itself ($|b| < 5^{\rm o}$) and joining the two sides.}
    \label{fig:FFTnoGP}
\end{figure}

Since the total signal is overwhelmingly dominated by the Galactic ridge, it is interesting to see what happens a little off the plane. To do that, we excise $|b|<5^{\rm o}$ and join the two sides (as if the central $10^{\rm o}$ did not exist). This creates a slight discontinuity there so it is imperfect, but still provides an indication. The result is shown in Fig. \ref{fig:FFTnoGP}.
It is interesting that the relative residuals are worse (with all models) when excising the Galactic plane. In absolute terms, the residuals are of course larger in the plane, but it is the opposite in relative terms. This can be understood, because the Galactic plane emission is dominated by $\pi_0$ emission from gas clouds for which we have good templates (even if imperfect), whereas the emission off the plane is more impacted by other phenomena such as inverse Compton emission from local cosmic-ray acceleration (not just the cosmic-ray sea).
The alternative IEMs reach the 3\% residual level, but do not improve it outside the plane. At those latitudes the direct likelihood model fares somewhat better than the IFT model.

\section{Conclusion}

We have worked on two alternative routes to build an improved Fermi-LAT interstellar emission model, both mixing gas templates with data-based features. Each of them provides significant improvement with respect to the current offical iem\_v07, prepared for 4FGL.
Both models reduce considerably the number of soft Galactic unassociated sources that dominate the LAT sources close to the Galactic plane.
A remaining open problem that this report does not address yet is the impact of the new models on degree-scale extended sources.

\printbibliography[title={References}]

@ARTICLE{LAT20_4FGL,
       author = {{Abdollahi}, S. and {Acero}, F. and {Ackermann}, M. and
                 {Ajello}, M. and {Atwood}, W.~B. and others},
        title = "{Fermi Large Area Telescope Fourth Source Catalog}",
      journal = {ApJS},
         year = 2020,
        month = mar,
       volume = {247},
       number = {1},
          eid = {33},
          doi = {10.3847/1538-4365/ab6bcb}}

@ARTICLE{LAT22_4FGLDR3,
       author = {{Abdollahi}, S. and {Acero}, F. and {Baldini}, L. and {Ballet}, J. and {Bastieri}, D. and others},
       title = "{Incremental Fermi Large Area Telescope Fourth Source Catalog}",
      journal = {ApJS},
         year = 2022,
        month = jun,
       volume = {260},
       number = {2},
          eid = {53},
          doi = {10.3847/1538-4365/ac6751}}

@ARTICLE{LAT24_4FGLDR4,
       author = {{Ballet}, J. and {Bruel}, P. and {Burnett}, T.~H. and {Lott}, B. and {The Fermi-LAT collaboration}},
        title = "{Fermi Large Area Telescope Fourth Source Catalog Data Release 4 (4FGL-DR4)}",
      journal = {arXiv e-prints},
         year = 2023,
        month = jul,
          doi = {10.48550/arXiv.2307.12546}}

@ARTICLE{LAT26_FL16Y,
       author = {{Ballet}, J. and {Bruel}, P. and {Burnett}, T.~H. and {Lott}, B.},
        title = "{Fermi-LAT 16-year Source List}",
      journal = {arXiv e-prints},
         year = 2026,
        month = feb,
          doi = {10.48550/arXiv.2602.22148}}

@ARTICLE{LAT26_GUs,
       author = {{Acero}, F. and {Acharyya}, A. and {Adelfio}, A. and {Ajello}, M. and {Aviano}, E. and {Baldini}, L. and {Ballet}, J. and {Bartolini}, C. and {Bastieri}, D. and {Becerra Gonzalez}, J. and et al.},
        title = "{Exploring the Nature of Galactic Unassociated Sources Detected by the Fermi-LAT}",
      journal = {ApJ},
         year = 2026,
        month = aug,
       volume = {1006},
       number = {2},
          eid = {188},
          doi = {10.3847/1538-4357/ae74d3}}

@ARTICLE{NIFTY23,
       author = {{Scheel-Platz}, L.~I. and {Knollm{\"u}ller}, J. and {Arras}, P. and {Frank}, P. and {Reinecke}, M. and {J{\"u}stel}, D. and {En{\ss}lin}, T.~A.},
        title = "{Multicomponent imaging of the Fermi gamma-ray sky in the spatio-spectral domain}",
      journal = {A\&A},
         year = 2023,
        month = dec,
       volume = {680},
          eid = {A2},
          doi = {10.1051/0004-6361/202243819}}

@ARTICLE{LAT09_LoopI,
       author = {{Casandjian}, Jean-Marc and {Grenier}, Isabelle},
        title = "{High Energy Gamma-Ray Emission from the Loop I region}",
      journal = {arXiv e-prints},
         year = 2009,
        month = dec,
          doi = {10.48550/arXiv.0912.3478}}

@ARTICLE{LAT14_bubbles,
       author = {{Ackermann}, M. and {Albert}, A. and {Atwood}, W.~B. and {Baldini}, L. and {Ballet}, J. and {Barbiellini}, G. and {Bastieri}, D. and {Bellazzini}, R. and {Bissaldi}, E. and {Blandford}, R.~D. and et al.},
        title = "{The Spectrum and Morphology of the Fermi Bubbles}",
      journal = {ApJ},
         year = 2014,
        month = sep,
       volume = {793},
       number = {1},
        pages = {64},
          doi = {10.1088/0004-637X/793/1/64}}

@ARTICLE{JMC22_dust,
       author = {{Casandjian}, Jean-Marc and {Ballet}, Jean and {Grenier}, Isabelle and {Remy}, Quentin},
        title = "{Evidence for Large-scale Excesses Associated with Low H I Column Densities in the Sky. I. Dust Excess}",
      journal = {ApJ},
         year = 2022,
        month = dec,
       volume = {940},
       number = {2},
        pages = {116},
          doi = {10.3847/1538-4357/ac9731}}

@ARTICLE{PJM17_galprop,
       author = {{Porter}, T.~A. and {J{\'o}hannesson}, G. and {Moskalenko}, I.~V.},
        title = "{High-energy Gamma Rays from the Milky Way: Three-dimensional Spatial Models for the Cosmic-Ray and Radiation Field Densities in the Interstellar Medium}",
      journal = {ApJ},
         year = 2017,
        month = sep,
       volume = {846},
       number = {1},
        pages = {67},
          doi = {10.3847/1538-4357/aa844d}}

@ARTICLE{Gor05_HEALPix,
       author = {{G{\'o}rski}, K.~M. and {Hivon}, E. and {Banday}, A.~J. and {Wandelt}, B.~D. and {Hansen}, F.~K. and {Reinecke}, M. and {Bartelmann}, M.},
        title = "{HEALPix: A Framework for High-Resolution Discretization and Fast Analysis of Data Distributed on the Sphere}",
      journal = {ApJ},
         year = 2005,
        month = apr,
       volume = {622},
       number = {2},
        pages = {759-771},
          doi = {10.1086/427976}}

@ARTICLE{Orlando2018,
       author = {{Orlando}, E.},
        title = "{Imprints of cosmic rays in multifrequency observations of the interstellar emission}",
      journal = {MNRAS},
         year = 2018,
        month = apr,
       volume = {475},
       number = {2},
        pages = {2724-2742},
          doi = {10.1093/mnras/stx3280}}

@ARTICLE{Planck48,
       author = {{Planck Collaboration} and {Aghanim}, N. and {Ashdown}, M. and {Aumont}, J. and {Baccigalupi}, C. and {Ballardini}, M. and {Banday}, A.~J. and {Barreiro}, R.~B. and {Bartolo}, N. and {Basak}, S. and et al.},
        title = "{Planck intermediate results. XLVIII. Disentangling Galactic dust emission and cosmic infrared background anisotropies}",
      journal = {A\&A},
         year = 2016,
        month = dec,
       volume = {596},
        pages = {A109},
          doi = {10.1051/0004-6361/201629022}}

\end{document}